\documentclass{l4dc2027}

\title[Learning2Measure in Plasma Etching]{Learning to Measure: Virtual Metrology with Coverage Guarantees under Decision-Dependent Feedback in Plasma Etching}
\usepackage{times}

\author{%
 \Name{Ziyan Li} \Email{ziyan810@mit.edu}\\
 \Name{Alex Carroll} \Email{alex629@mit.edu} \\
 \Name{Elenna Dugundji} \Email{elenna\_d@mit.edu} \\
 \addr MIT Center for Transportation and Logistics, 1 Amherst St., Cambridge, MA 02142, USA
 \AND
 \Name{Duane Boning} \Email{boning@mit.edu}\\
 \addr MIT Microsystems Technology Laboratories, 50 Vassar St., Cambridge, MA 02139, USA%
}

\usepackage{booktabs}
\usepackage{multirow}
\usepackage{float}
\usepackage{threeparttable}

\begin{document}

\maketitle

\begin{abstract}%
Learning to make reliable decisions in physical systems is challenging when observations are costly, delayed, and selectively acquired. Measurement decisions then determine not only immediate costs but also the information available for future learning, creating a feedback loop for prediction and control. We study this loop in virtual metrology for plasma etching, where each wafer's etch-depth map is either predicted from sensor data and observable chamber states or physically measured at a cost. A two-stage online Bayesian learning model predicts wafer-level mean etch depth and then its spatial map, updating its beliefs as physical measurements become available. We extend adaptive conformal inference to delayed, policy-selected feedback through inverse-propensity weighting. We prove that, under any measurement policy with bounded delay, the long-run miscoverage rate over $T$ wafers exceeds its target by at most $\mathcal{O}(1/\sqrt{T})$ with high probability. 
Measurement policies built on this belief explore the trade-off between the cost of metrology and the risk of undetected prediction deviations. On a public etch dataset processed in time order, the proposed model predicts the testing wafers effectively, and its prediction intervals narrow while learning online from delayed measurements. For a given measurement cost, the belief-driven policies measure fewer wafers while keeping prediction accuracy close to that of measuring all wafers. The proposed framework connects statistical learning, uncertainty quantification, and sequential decision making in physical systems where observations themselves are controlled actions.

\end{abstract}


\section{Introduction}

Physical metrology is essential for monitoring semiconductor manufacturing processes, but measuring every wafer consumes valuable equipment capacity and delays the availablity of process information. Virtual metrology (VM) predicts wafer characteristics using equipment sensor data, recorded process conditions, and previous physical measurements, reducing the need for physical inspection \citep{kang2009virtual}. In Bosch deep reactive-ion etching (DRIE), the quantity of interest is the etch depth, which varies spatially across the wafer. Reducing physical inspection, however, introduces a sequential decision problem: which wafers should be measured to balance metrology costs against the risk of undetected prediction errors, and how should predictions and their uncertainty be updated as delayed measurements become available?

Existing VM research has investigated multiple approaches to both prediction and adaptation. For plasma etching, multivariate regression \citep{zeng2009virtual} and Gaussian process regression \citep{lynn2010gaussian} map sensor data to measured outcomes, while moving-window \citep{lynn2011global}, locally weighted \citep{hirai2015adaptive}, and Bayesian models \citep{lang2022understanding} adapt as process conditions change. On the public Bosch DRIE dataset \citep{sayyed2025multi}, recent studies predict wafer-level etch depth with uncertainty quantification \citep{sayyed2026knowledge} and spatial etch profiles from sensor time series \citep{kim2026wafer}. These previous studies take the set of measured wafers as given, wheras \emph{which} wafers to measure is a separate question. 

Reliance indices quantify the confidence of each VM prediction \citep{cheng2008evaluating}, and sampling strategies have used predictive uncertainty to guide metrology decisions \citep{kurz2014sampling,susto2017dynamic}. More recent work has explicitly combined online VM adaptation with uncertainty-aware selection, using an online Gaussian process on chemical-mechanical planarization \citep{han2025comparative} or joint optimization of model adaptation and physical metrology policies for plasma etching \citep{bertelson2026uncertainty}. 
Adaptive conformal inference (ACI) adjusts the prediction interval after each observed outcome so that the long-run miscoverage rate reaches a target under arbitrary distribution shifts \citep{gibbs2021adaptive, gibbs2024conformal}. ACI assumes that each outcome is observed before the next prediction. Recent extensions relax this assumption in one direction at a time. Importance-weighted updates handle intermittent outcomes \citep{zhao2025conformalized}, with guarantees in expectation over the feedback \citep{wang2025mirror}. A delayed update handles outcomes that all arrive a fixed number of steps later, at the cost of a term that grows with the delay \citep{halabi2026adaptive}. Metrology sampling needs both at once: etch-depth maps return after varying delays, and only for the wafers that policy selected.   

his work studies a feedback loop that few of the preceding approaches address. A belief-based policy decides which wafers to measure, and only the etch-depth maps of those wafers, returned after varying delays, can update the model and correct the intervals. The challenge is to keep the intervals reliable in this loop while balancing metrology cost, prediction accuracy, and the risk of undetected prediction errors. We develop an online learning framework that couples Bayesian VM, coverage control, and sequential measurement decisions under delayed, policy-selected feedback. First, a two-stage linear Gaussian model predicts wafer-level mean etch depth and spatial profiles, updating its posterior as depth maps arrive. Second, we prove that under any policy with a minimum measuring probability and bounded delays, the miscoverage rate exceeds its target by at most $\mathcal{O}(1/\sqrt{T})$ with high probability. Third, the calibrated predictions guide metrology policies that balance measurement costs, undetected error risks, and information value. We evaluate this coupled formulation on chronological Bosch DRIE data across fixed schedules, uncertainty-based rules, planning methods, and reinforcement learning.


\begin{figure}[htbp!]
    \centering
    \includegraphics[width=1\linewidth]{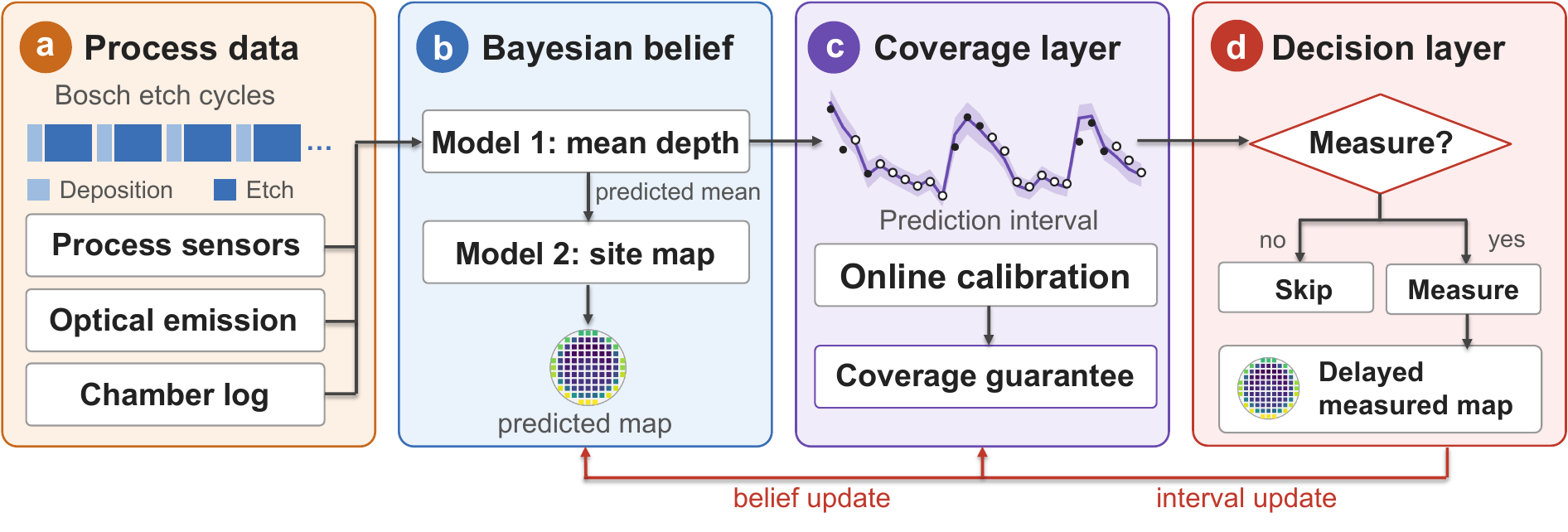}
    \caption{Framework overview. (a) Process sensors, optical emission, and chamber logs from the Bosch cycles. (b) The Bayesian belief predicts the mean depth and the site map. (c) The coverage layer calibrates the prediction intervals online. (d) The decision layer determines the measurement policy. A measured map returns after a delay and updates both the belief and the intervals.}
    \label{fig:framework}
\end{figure}

\section{Problem Setting}

Deep Reactive Ion Etching (DRIE) creates deep, narrow structures in silicon wafers, particularly in semiconductor manufacturing and microelectromechanical systems (MEMS). In the Bosch process, each wafer runs nearly 100 repetitions of three phases: deposition ($\sim$1.4\,s), during which C$_4$F$_8$ plasma forms a thin fluorocarbon film on the exposed surfaces; breakthrough ($\sim$1.4\,s), during which directional ion bombardment removes the film from the trench bottom while keeping the sidewalls protected; and main etch ($\sim$3\,s), in which SF$_6$ plasma removes the exposed silicon. After the chamber is cleaned and conditioned, wafers are processed one after another in lots up to ten. The output is the etch-depth map $W_n \in \mathbb{R}^{89}$ of wafer $n$, measured at 89 sites, and its mean depth $\bar{W}_n$. 

We formulate metrology selection for Bosch DRIE as a partially observed sequential decision problem with policy-selected and delayed measurements. Figure~\ref{fig:framework} illustrates the proposed structure. Wafer $n$ is etched under a chamber state with a known part $K_n$ that is recorded in the tool log and a hidden part $H_n$ that is observed from noisy sensor and optical emission data $S_n$. Every wafer reveals $x_n=(K_n,S_n)$ when etching ends, but its depth map $W_n$ only if it is measured. From the posterior belief given all the returned maps so far, the controller predicts $\hat{W}_n$ with a prediction interval and chooses a measurement probability $\pi_n\geq \pi_{\min}$. The action $a_n \sim \mathrm{Bernoulli}(\pi_n)$ measures ($a_n=1$) or skip ($a_n=0$) the wafer, and a measured map returns after a delay $d_n\leq D$. 

\section{Methodology}

\subsection{Data Structure}
\label{dataset}
We used the open-source Bosch Deep Reactive-Ion Etching (DRIE) dataset \citep{sayyed2025multi}, which contains 88 wafers across 10 lots, each with physically measured etch depth maps. Because the lot IDs follow chronological processing order, we preserved this ordering when dividing the data into a training dataset (lots 1-7, 65 wafers) and testing dataset (lots 8-10, 23 wafers).

The dataset also contains 22 real-time sensor signals sampled at 5 Hz, including gas flow rates, pressures, temperatures, and power measurements, alongside optical emission spectroscopy (OES) data spanning 3,648 wavelength channels. 
Each sensor signal is summarized using its mean and standard deviation within each phase, averaged over cycles, while the spectra are summarized using 15 quantities per phase, such as spectral-line intensities, total emission, temporal rise, and intensity ratios. This process yields 177 candidate features. With 65 training wafers, a large input set risks overfitting, so three feature sets are then considered: the full set of 177 features as a benchmark, a reduced set of 45 features obtained using functional principal component analysis (fPCA) \citep{sayyed2026knowledge}, and a subset of 12 physics-guided features listed in Appendix \ref{tab:physics_features}. The 12 quantities cover fluorine supply and passivation, ion energy and flux, and the load, thermal, and pumping state of the tool.

\subsection{Prediction}
\label{System}
Following \citet{lang2022understanding}, we assume the recipe $R$ is fixed and the chamber state $C$ determines both the observed sensor signals $S$ and the wafer outcome $W$. Importantly, the sensor signals do not directly determine the wafer outcome; rather, both reflect the underlying chamber conditions. Unlike their setting, the tool log records part of the chamber state. These records identify each wafer's lot and position within the lot, the most recent chamber cleaning and conditioning events, plasma lead-in time, the number of failed plasma strikes, and idle time between wafers. We therefore represent the chamber state as $C=(K,H)$, where $K$ contains the known process information and $H$ represents the remaining hidden state. Dropping the wafer index,
\begin{align}
    S & = A_{S,K}K+A_{S,H}H+\varepsilon_S, & \varepsilon_S \sim \mathcal{N}(0,\Sigma_S) \\
    W & = A_{W,K}K+A_{W,H}H+\varepsilon_W, & \varepsilon_W \sim \mathcal{N}(0,\Sigma_W), \label{eq:sys_w}
\end{align}
where $W\in \mathbb{R}^{89}$ denotes the wafer's depth map. Averaging the 89 rows of \eqref{eq:sys_w} gives the mean depth
\begin{align}
    \bar{W} & = A_{\bar{W},K}K+A_{\bar{W},H}H+\varepsilon_{\bar{W}}, & \varepsilon_{\bar{W}}\sim \mathcal{N}(0,\sigma_{\bar{W}}^2). \label{eq:mean_depth}
\end{align}
We predict in two stages, each a Bayesian linear regression with an exact Gaussian posterior. In the first stage, we predict the mean etch depth from $x=(K,S)$. In the second stage, we predict the depth at each site from $z=(\bar{W},K)$.


\subsubsection{Mean Depth}

To infer the hidden state $H$ from the sensors $S$, assume $H \sim \mathcal{N}(0, \Sigma_H)$ is independent of $\varepsilon_S$ and $\varepsilon_{\bar{W}}$. Using the pseudoinverse $A_{S,H}^+$, we set $\hat{H} = A_{S,H}^+(S - A_{S,K}K)$. Substituting into \eqref{eq:mean_depth} gives the prediction under the true coefficients,
\begin{equation}
\hat{\bar{W}}^* = (A_{\bar{W},K} - A_{\bar{W},H}A_{S,H}^+ A_{S,K})K + A_{\bar{W},H}A_{S,H}^+ S = A_M X.
\end{equation}
We model $\bar{W}=A_M X+e$ with $e\sim\mathcal{N}(0,\sigma_e^2)$ independent of $X$. This is exact when $A_{S,H}$ has full column rank and $\Sigma_S\to 0$; otherwise it is an approximation, since $e$ contains $-A_{\bar W,H}A_{S,H}^{+}\varepsilon_S$, which also enters $S$. We learn $A_M$ with prior $\mathcal{N}(\mu_A^0, \Sigma_A^0)$ and posterior $\mathcal{N}(\mu_A, \Sigma_A)$, updated in closed form as depth maps return. The prediction and its error variance are 
\begin{equation}
    \bar{W}-\hat{\bar{W}}=e+(A_M-\mu_A)X, \qquad \sigma_{\text{pred}}^2=\sigma_e^2+X^\top \Sigma_A X
\end{equation}
where $e$ and $A_M-\mu_A$ are independent. $X^\top \Sigma_A X$ shrinks as maps return, while $\sigma_e^2$ does not.

\subsubsection{Site Depth}

We assume that the hidden state affects each site in proportion to the mean depth, $A_{W,H}(s)=g(s)A_{\bar{W},H}$, where $g(s)$ is defined as a site gain. Subtracting $g(s)$ times the mean-depth equation from row $s$ of \eqref{eq:sys_w} eliminates $H$:
\begin{equation}
    W(s)=A_Z(s)z+e(s)
\end{equation}
where $z=(\bar{W},K)$, $A_Z(s)=(g(s), A_{W,K}(s)-g(s)A_{\bar{W},K})$, and $e(s)=\varepsilon_{W}(s)-g(s)\varepsilon_{\bar{W}}, e(s)\sim\mathcal N(0,\sigma_e(s)^2)$.
This is the same form as the mean depth prediction and it is linear in $A_Z(s)$ because $\bar W$ is measured on every returned map. We learn $A_Z(s)$ as depth maps return with prior $\mathcal{N}(\mu_Z^0,\Sigma_Z^0)$ and posterior $\mathcal{N}(\mu_Z(s),\Sigma_Z(s))$.

\subsubsection{Prediction of a New Wafer}

When wafer $n$ is processed and its map has not been measured, site depth is predicted by $z=(\bar{W},K)$, giving $\hat W(s) = \mu_Z(s)\, \hat z$. 
The variance of the site-depth prediction error is
\begin{equation}
    \sigma_{\text{pred}}^2(s)=\hat{Z}^\top \Sigma_Z(s)\hat{Z}+(\hat{g}(s)^2+\text{Var}(g(s)))\sigma_{\text{pred}}^2+\sigma_e(s)^2
\end{equation}
Here $\hat g(s)$ and $\mathrm{Var}\,g(s)$ are the posterior mean and variance of the gain. Both posteriors are computed exactly whenever a map returns, so they do not depend on the order of the returning maps. 

\subsection{Adaptive Conformal Inference}

We calibrate prediction intervals online via adaptive conformal inference (ACI) \citep{gibbs2021adaptive}, modified for selective and delayed feedback. We first define the nonconformity score of wafer $n$ as its normalized mean-depth error \citep{lei2018distribution},
\begin{equation}
\rho_n = \frac{|\bar{W}_n - \hat{\bar{W}}_n|}{z_{0.95}\sigma_{\text{pred},n}}
\end{equation}
where $z_{0.95} \approx 1.645$ is the $0.95$ standard normal quantile. The prediction interval $\hat{\bar{W}}_n \pm q z_{0.95}\sigma_{\text{pred},n}$ covers $\bar{W}_n$ if and only if $\rho_n \le q$. For target coverage $1 - \alpha = 0.9$, let $m_n = \mathbf{1}\{\rho_n > q_n\}$ denote the miscoverage indicator, where $q_n$ is the multiplier used to predict wafer $n$. With every outcome observed at once, ACI updates $q \leftarrow q + \kappa(m_n - \alpha)$ with step $\kappa > 0$ \citep{angelopoulos2023conformal}. Here $m_n$ is observed only if wafer $n$ is measured, and only when its map returns. Updating on measured wafers alone would bias $q$, so we split the update into an outcome-independent step and an inverse-probability-weighted step:
\begin{equation}
q \leftarrow \begin{cases} 
\text{clip}(q - \kappa\alpha) & \text{when predicting wafer } n, \\ 
\text{clip}\left(q + \kappa\frac{a_j m_j}{\pi_j}\right) & \text{when wafer } j\text{'s measurement returns} \label{eq:aci}
\end{cases}
\end{equation}
where $\text{clip}$ restricts $q$ to $[q_{\min}, q_{\max}] = [0.5, 10]$ and $q$ starts at 1. Given the history $\mathcal{D}_j$ before wafer $j$'s measuring decision, $m_j$ and $\pi_j$ are fixed and $\mathbb{E}[a_j \mid \mathcal{D}_j] = \pi_j$. Ignoring clip, the expected total move attributed to wafer $j$ is $\mathbb{E}\left[-\kappa\alpha + \kappa\frac{a_j m_j}{\pi_j} \,\middle|\, \mathcal{D}_j\right] = \kappa(m_j - \alpha)$, which is the full-feedback step. The interval narrows at every prediction, whether or not any map has returned, and widens by $\kappa/\pi_j$ when a returned map reveals a miss. 


We run five instances with different step sizes $\kappa_k \in \{0.01, 0.02, 0.05, 0.1, 0.2\}$, each applying \eqref{eq:aci} in parallel and set the weighted average $q = \sum_k \omega_k q_k$ \citep{gibbs2024conformal}. All are updated with the misses of the prediction interval, so the guarantee of Section~\ref{sec:guarantee} applies to it directly.

\subsection{Coverage Guarantee}
\label{sec:guarantee}

We treat the depth maps as a fixed sequence independent of measurement decisions. Let $\mathcal{D}_n$ denote all history recorded prior to selecting $a_n$.
At wafer $n$, any returning measurements first widen $q$, wafer $n$ is predicted using the resulting $q_n$, and $q_n$ is then narrowed via \eqref{eq:aci}, yielding $q_{T+1}$ after wafer $T$. 
Theorem \ref{thm:coverage} shows that the long-run miscoverage rate is bounded by $\alpha$ plus vanishing $O(1/\sqrt{T})$ terms.

\begin{theorem}[Coverage with delayed, policy-chosen feedback]\label{thm:coverage}
Fix $\kappa > 0$. Suppose the policy measures wafer $n$ with a probability $\pi_n \ge \pi_{\min} > 0$, every measured map returns within $D$ wafers, and $q$ never reaches $q_{\max}$. 
Then for any $T \ge 1$ and $\delta \in (0, 1]$, with probability at least $1 - \delta$ over the measuring decisions, 
\begin{equation}\label{eq:hp}
  \frac{1}{T}\sum_{n=1}^{T} m_n \;\le\; \alpha + \frac{q_{T+1} - q_1}{\kappa T} + \frac{D+1}{T} + \frac{1}{\pi_{\min}}\sqrt{\frac{\ln(1/\delta)}{2T}}.
\end{equation}
\end{theorem}

\begin{proof}
When every map is measured and returns at once, how far $q$ moves follows the standard argument by telescoping \citep{gibbs2021adaptive, angelopoulos2023conformal}. Two more steps handle selection and delay. 
(i) Wafer $j$ is measured with probability $\pi_j$, so weighting its miss by $1/\pi_j$ makes the weighted count of misses equal the true count on average. Each weighted miss is at most $1/\pi_{\min}$. The Hoeffding inequality therefore keeps the two counts within the last term of \eqref{eq:hp}, with probability at least $1-\delta$.
(ii) By wafer $T$, the maps of wafers $1, \dots, T-D-1$ have all returned. Only the last $D+1$ wafers can still be missing, and they add at most $(D+1)/T$ to the rate.
The full proof, together with an expectation version, is given in Appendix~\ref{app:coverage}.

\end{proof}

Since $q_1, q_{T+1} \in [q_{\min}, q_{\max}]$, the second and third terms of \eqref{eq:hp} are $O(1/T)$, and the last term dominates. The miscoverage rate is at most $\alpha + O\big(\pi_{\min}^{-1}\sqrt{\ln(1/\delta)/T}\big)$, where the constant depends on $\kappa$, $q_{\max} - q_{\min}$ and $D$ but not on $T$. Under any such policy, the miscoverage rate therefore exceeds its target by at most $O(1/\sqrt{T})$ with probability at least $1-\delta$.

\begin{corollary}[Site coverage]\label{cor:site}
Let $m^{\mathrm{site}}_n \in [0,1]$ be the fraction of the 89 sites of wafer $n$ outside $\hat W_n(s) \pm q^{\mathrm{site}}_n z_{0.95}\, \sigma_{\mathrm{pred},n}(s)$, where a separate site multiplier $q^{\mathrm{site}}$ follows the updates of $q$ with $m^{\mathrm{site}}_n$ in place of $m_n$.
Under the conditions of Theorem~\ref{thm:coverage} for $q^{\mathrm{site}}$, the bound \eqref{eq:hp} holds with $m_n$ replaced by $m^{\mathrm{site}}_n$.
\end{corollary}

\begin{proof}
The proof of Theorem~\ref{thm:coverage} uses only that $0 \le m_n \le 1$ and that $m_n$ is fixed before $a_n$ is drawn; both hold for $m^{\mathrm{site}}_n$.
\end{proof}


\subsection{Metrology Decision Policy}

\subsubsection{Synthetic Data Generation for Training}
\label{sec:generator}
Training a reinforcement learning policy requires more wafers than are available in the dataset. We generate a synthetic training dataset by running the system described in Section~\ref{System} in lots of 10 wafers. For wafer $n$ at position $k$ of its lot, the generator draws, in order:
\begin{enumerate}
    \item the known chamber state $K_n$ by sampling from the real training data;
    \item the hidden chamber state $H_n \sim \mathcal{N}(0,\sigma_{H,k}^2)$, with a larger standard deviation on the first wafer of a lot;
    \item the mean depth $\bar{W}_n=A_{\bar{W},K}K_n+H_n$, with $H_n$ in units of mean depth and a new level drawn for each lot;
    \item the depth map $W_n(s)=A_Z(s)Z_n+e_n(s)$ with $Z_n=(\bar{W}_n, K_n)$ and a site pattern drawn for each lot;
    \item the sensor signals $S_n = A_{S,K}K_n+A_{S,H}H_n+\varepsilon_S$.
\end{enumerate}
All coefficients and standard deviations are fitted on the real training lots. The belief then sees $K_n$ and $S_n$, and the map $W_n(s)$ only if the policy measures the wafer. To make the policy robust, each training stream rescales the standard deviation at random, and we also include stress events switched on at random \citep{lang2022understanding}, such as an unusual depth within a lot, a failing sensor, and a slow drift of the sensors.  

\subsubsection{Objectives and Sampling Policies}

What the policy cares about is an out-of-tolerance wafer that is not measured. Let $\mathrm{out}_n = \mathbf{1} \{|\bar W_n - \hat{\bar W}_n| > \tau\}$, where $\tau$ is a pre-defined tolerance on the mean depth, 
and call an unmeasured wafer with $\mathrm{out}_n(1 - a_n) = 1$ an escape. Each wafer costs
\begin{equation}\label{eq:cost}
    c_n = \frac{(\bar W_n - \hat{\bar W}_n)^2}{r^2} + c_m\, a_n + c_p\, \mathrm{out}_n(1 - a_n),
\end{equation}
the squared prediction error is scaled by a scale parameter $r^2$ plus a measurement cost $c_m$ and a penalty $c_p$ per escape. Every policy outputs a probability $\pi_n\geq \pi_{\min}=0.1$ of measuring wafer $n$. Let $\hat{P}_n$ be the predicted probability that wafer $n$ is out of tolerance. We compare:
\begin{itemize}
    \item \emph{Schedules}: measure all wafers; every $k$-th wafer; the first wafer of each lot; or a random fraction $1/k$.
    \item \emph{Risk threshold}: measure if $\hat P_n > \theta$. With $\theta = c_m/c_p$, this measures exactly when the expected escape penalty exceeds the price.
    \item \emph{Uncertainty threshold}: measure if $q_n\sigma_{\text{pred},n} > u$ \citep{kurz2014sampling}.
    \item \emph{Myopic planner}: measure if this one measurement pays for itself, $c_m < c_p\hat P_n + G_n$, where $G_n$ is the expected reduction of the squared error of later wafers.
    \item \emph{Dynamic programming (DP)}: minimize the expected cost \eqref{eq:cost} over the rest of the lot and the next one, and apply only its first decision.
    \item \emph{Reinforcement learning (RL)}: a Proximal Policy Optimization (PPO) policy \citep{schulman2017proximal}, trained on synthetic streams (Section~\ref{sec:generator}) with reward $-c_n$.
\end{itemize}

\section{Results}

All experiments use the chronological split of Section~\ref{dataset}; the synthetic generator and the fPCA feature selection use lots 1--7 only. The belief starts cold at the first wafer of lot 1 and updates online through all ten lots; metrics are reported on lots 8--10. Unless stated otherwise, maps return after a random delay of 0--3 wafers, and results are averaged over 5 random seeds. 

\subsection{Prediction}

Table~\ref{tab:prediction} compares RMSE on lots 8--10 under full inspection, with maps returned immediately or after a random 0--3 wafer delay, for each feature set.


\begin{table}[H]
\centering
\small
\setlength{\tabcolsep}{3.5pt}
\begin{threeparttable}
\caption{Prediction quality on the testing lots 8--10, every wafer measured: RMSE per site and of the mean depth (\textmu{}m), and the coverage of the calibrated 90\% intervals (mean depth under $q$, sites under $q^{\mathrm{site}}$). Random delay, mean over 5 seeds.}
\label{tab:prediction}
\begin{tabular*}{\linewidth}{@{\extracolsep{\fill}}lcccccccc@{}}
\toprule
 & \multicolumn{4}{c}{no delay} & \multicolumn{4}{c}{random delay} \\
\cmidrule(lr){2-5} \cmidrule(lr){6-9}
 & \multicolumn{2}{c}{RMSE} & \multicolumn{2}{c}{coverage (\%)} & \multicolumn{2}{c}{RMSE} & \multicolumn{2}{c}{coverage (\%)} \\
\cmidrule(lr){2-3} \cmidrule(lr){4-5} \cmidrule(lr){6-7} \cmidrule(lr){8-9}
features & site & mean & mean & sites & site & mean & mean & sites \\
\midrule
none (past measurements only) & 0.383 & 0.357 & 87.0 & 88.0 & 0.386 & 0.360 & 85.2 & 88.6 \\
$K$ without ids + physical features & 0.332 & 0.315 & 82.6 & 86.6 & 0.327 & 0.314 & 86.1 & 86.8 \\
$K$ only & 0.125 & 0.077 & 95.7 & 95.6 & 0.147 & 0.098 & 99.1 & 96.6 \\
$K$ + all 177 sensor features & 0.126 & 0.078 & 100.0 & 95.7 & 0.151 & 0.102 & 100.0 & 95.9 \\
$K$ + functional embedding$^\dagger$ & \textbf{0.124} & \textbf{0.076} & 100.0 & 95.6 & 0.147 & 0.097 & 100.0 & 96.6 \\
$K$ + selected physical features & \textbf{0.124} & 0.077 & 95.7 & 95.2 & \textbf{0.137} & \textbf{0.087} & 98.3 & 96.1 \\
Gaussian process$^\dagger$ & 0.166 & 0.112 & -- & 93.0$^\ast$ & -- & -- & -- & -- \\
\bottomrule
\end{tabular*}
\begin{tablenotes}\footnotesize
\item[] $^\dagger$Reimplemented from \citet{sayyed2026knowledge}. The Gaussian process is fitted once on lots 1--7 and not updated, so its error does not depend on the delay. $^\ast$Its own 90\% intervals, without the coverage layer.
\end{tablenotes}
\end{threeparttable}
\end{table}

The known chamber state $K$ carries most of the prediction information: every feature set that includes $K$ with its lot and position indicators reaches $0.124$--$0.126\,\mu\text{m}$ per-site Root Mean Squared Error (RMSE) without delay, while the sensors without these indicators raise per-site RMSE to $0.332\,\mu\text{m}$. Under random delays, where recent depth maps are often unavailable, the 12 physical features reduce the per-site error from $0.147$ to $0.137~\mu$m, whereas all 177 features ($0.151$) and the functional embedding ($0.147$) do not. The belief's nominal 90\% prediction intervals cover 94--98\% of the sites when $K$ includes the indicators, but only 84\% without them. 



\subsection{Sampling Policies}

A sampling policy trades measurements against escapes. Every measurement has a price, and every skipped wafer risks an escape. A good policy therefore spends its measurements on the wafers most likely to escape. We evaluate all policies under three price/penalty settings and at the tighter tolerance $\tau = 0.15~\mu$m, where 13.9\% of the test wafers are out of tolerance even when every wafer is measured (Table~\ref{tab:policies}). When measurements are expensive (price 2), RL is the cheapest policy. With price 2 and penalty 4, it measures 40\% of wafers with no escape, achieving the same per-site RMSE as measuring all wafers, at less than half cost (0.997 against 2.192). When measurements are cheap (price 0.5) and the escape penalty is high, the cost-aware policies (RL, DP, and the myopic planner) become more conservative, measuring at least 80\% of wafers. The fixed and random schedules cost more than the best cost-aware policy in every setting. 


\begin{table}[tb!]
\centering
\small
\setlength{\tabcolsep}{2.5pt}
\caption{Sampling policies on the testing lots at tolerance $\tau = 0.15$\,\textmu{}m (delay 0--3 wafers, mean over 5 seeds). RL, DP and the myopic planner are shown for the price/penalty setting they were built for. Coverage of the learned 90\% intervals: mean depth under $q$, sites under $q^{s}$; $u$ in \textmu{}m. The best value in each column is in bold.}
\label{tab:policies}
\begin{tabular}{@{}lcccccccc@{}}
\toprule
\multirow{2}{*}{policy} & \multirow{2}{*}{\shortstack{measured\\(\%)}} & \multirow{2}{*}{\shortstack{per-site\\RMSE (\textmu{}m)}} & \multirow{2}{*}{\shortstack{escapes\\(\%)}} & \multicolumn{2}{c}{coverage (\%)} & \multicolumn{3}{c}{\shortstack{cost per wafer\\(price/penalty)}} \\
\cmidrule(lr){5-6} \cmidrule(lr){7-9}
 & & & & \makebox[0.95cm]{mean} & \makebox[0.95cm]{sites} & \makebox[0.95cm]{2/0} & \makebox[0.95cm]{2/4} & \makebox[0.95cm]{0.5/4} \\
\midrule
RL (PPO), 2/0 & 9.6 & 0.161 & 13.0 & 94.8 & 97.1 & \textbf{0.488} & -- & -- \\
RL (PPO), 2/4 & 40.0 & \textbf{0.137} & \textbf{0.0} & 100.0 & 97.9 & -- & \textbf{0.997} & -- \\
RL (PPO), 0.5/4 & 93.9 & \textbf{0.137} & 0.9 & 98.3 & 96.1 & -- & -- & 0.696 \\
DP, 2/0 & 19.1 & 0.192 & 28.7 & 82.6 & 88.4 & 0.933 & -- & -- \\
DP, 2/4 & 38.3 & 0.154 & 6.1 & 87.0 & 94.3 & -- & 1.255 & -- \\
DP, 0.5/4 & 85.2 & \textbf{0.137} & \textbf{0.0} & 100.0 & 98.1 & -- & -- & 0.612 \\
myopic planner, 2/0 & 13.0 & 0.201 & 20.0 & 94.8 & 95.4 & 0.930 & -- & -- \\
myopic planner, 2/4 & 35.7 & 0.160 & 8.7 & 93.0 & 93.3 & -- & 1.361 & -- \\
myopic planner, 0.5/4 & 80.0 & 0.141 & \textbf{0.0} & 100.0 & 97.6 & -- & -- & \textbf{0.607} \\
\midrule
risk threshold, $\theta = 0.2$ & 44.3 & 0.161 & 6.1 & 92.2 & 92.5 & 1.199 & 1.443 & 0.777 \\
uncertainty threshold, $u = 0.2$ & 21.7 & 0.166 & 18.3 & 87.8 & 92.5 & 0.770 & 1.500 & 1.174 \\
fixed schedule, every 3rd & 35.7 & 0.167 & 15.7 & 99.1 & 97.8 & 1.077 & 1.703 & 1.168 \\
random schedule, 1 in 2 & 45.2 & 0.169 & 3.5 & 93.0 & 93.9 & 1.353 & 1.493 & 0.814 \\
measure all & 100.0 & \textbf{0.137} & \textbf{0.0} & 98.3 & 96.1 & 2.192 & 2.192 & 0.692 \\
\bottomrule
\end{tabular}
\end{table}

\begin{figure}[htbp!]
    \centering
    \includegraphics[width=0.9\linewidth]{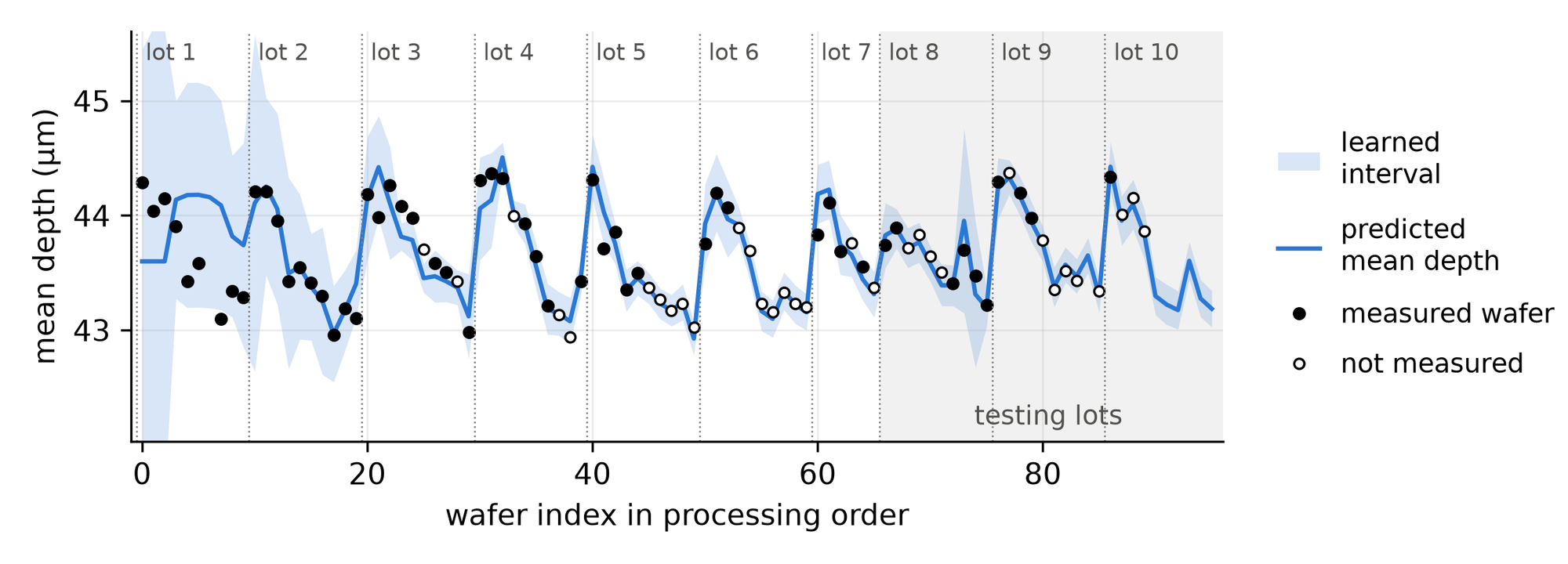}
    \caption{The PPO policy under price 2, penalty 4, and $\tau = 0.15~\mu$m, one seed, random delay 0--3 wafers. Filled black dots denote measured wafers, while open dots are shown for evaluation only and are never seen by the model. }
    \label{fig:ppo_stream}
\end{figure}

Figure~\ref{fig:ppo_stream} follows the PPO policy trained at price 2 and penalty 4 for one seed. The policy measures every wafer of the first two lots, while the model is still uncertain, and fewer as it learns. Ten of the 23 test wafers are measured, mostly at the start of a lot, where the depth changes most. The figure shows the proposed model learns the etch-depth pattern, the coverage layer keeps the prediction interval near its target, and the policy measures fewer wafers as the model becomes more confident. 

\section{Conclusion}

This paper develops an online virtual metrology framework for Bosch DRIE that integrates two-stage linear Gaussian prediction, a coverage layer that calibrates its intervals from delayed feedback on the measured wafers only, and sequential measurement selection under delayed, policy-dependent feedback. The known chamber state, especially the lot and the position of each wafer, accounts for most of the prediction accuracy. On the testing lots the per-site RMSE falls from 0.386 to 0.137~\textmu{}m with selected physical features. With the setting of measurement price 2 and penalty of 4, the RL policy measures 40\% of the testing wafers, with no escapes and the same per-site RMSE as measuring all wafers. The coverage guarantee holds for any policy that measures each wafer with probability at least $\pi_{\min}$, so the three parts can be changed independently. 

The study has several limitations. It used only one chamber, one recipe, and 10 lots. The proved guarantee is a long-run bound, which is not informative at this data length. The lot and position indicators rely on a fixed schedule of cleaning before each lot, but in a real fab there could be mixed recipes and variable cleaning intervals. Moreover, the model is linear and Gaussian, and the policies are trained for predefined cost settings, so the policies must be retrained when the prices change. 

Several extensions follow from this study. First, generalizing the model to other recipes and chambers requires different inputs and more data. Second, the policy could also be trained on the weighted site predictions, choosing to measure wafers whose mean depth is good but per-site depth is uncertain. Finally, tightening the coverage bound for short sequences is left for future work.


\section*{Generative AI Use}

Generative AI tools were used to write and debug experiment code, and correct grammar. We validated the theorem and its proof using LEAN~4. The authors reviewed and verified all AI-assisted content and take responsibility for the final content of the paper.

\acks{This work was supported by the MIT Generative AI Impact Consortium (MGAIC). The authors acknowledge the MIT Office of Research Computing and Data (ORCD) for providing high-performance computing resources on the Engaging cluster that contributed to the results reported in this paper.}

\clearpage
\bibliography{l4dc2027-sample}

\appendix
\clearpage
\section{Selected Physics-Guided Features}
\label{app:physics_features}

\begin{table}[htbp]
\floatconts
  {tab:physics_features}
  {\caption{Twelve physics-guided features, each representing the run-averaged value of a quantity measured during a specific process phase.}}
  {\small
  \begin{tabular}{lll}
  \toprule
  Quantity & Phase & Physical meaning \\
  \midrule
  F\,I emission, nine lines & main etch & fluorine supply \\
  C$_2$\,/\,F\,I & deposition & passivant/etchant balance \\
  C$_2$ share of total emission & deposition & passivation regime \\
  F\,703\,/\,F\,685 line ratio & main etch &  electron energy distribution  \\
  platen peak-to-peak voltage & breakthrough & ion energy and flux \\
  platen peak-to-peak voltage     &  main etch    & ion energy and flux \\
  platen load-capacitor position  & main etch    & platen load impedance \\
  source reflected power & deposition   & source load in C$_4$F$_8$, wall condition \\
  helium backside flow & main etch    & wafer thermal contact \\
  heater 2 temperature &  main etch    & chamber wall temperature \\
  heater 4 temperature & main etch    & chamber wall temperature  \\
  foreline pressure               & main etch    & pumping and by-product load               \\
  \bottomrule
  \end{tabular}}
\end{table}

\section{Proof of Theorem~\ref{thm:coverage}}
\label{app:coverage}

\begin{proof}
    If $T\leq D+1$, $\frac{D+1}{T}\geq 1$, so the inequality holds trivially. 
    
    When $T\geq D+2$, 
    define $A_T=\{j:j+1+d_j \leq T \}$ as the set of wafer indices whose measurements, if taken, would have returned before wafer $T$ is predicted. The multiplier $q$ is updated in two parts: narrowing when predicting each wafer and widening when a measured wafer's result becomes available. 
    \begin{itemize}
        \item Narrowing: $\mathrm{clip}(q-\kappa\alpha)-q\geq -\kappa\alpha$. Across $T$ wafers, the cumulative narrowing contribution is at least $-\kappa\alpha T$.
        \item Widening: measured wafers add $\kappa \frac{m_j}{\pi_j}$, while unmeasured wafers add 0. Based on the definition of $a_j\in\{0,1\}$, both cases can be written as $a_j \kappa \frac{m_j}{\pi_j}$. Summing over the measured wafers gives $\kappa \sum_{j\in A_T} a_j \frac{m_j}{\pi_j}$.
    \end{itemize}
    Telescoping these updates yields
    \[
    q_{T+1}-q_1 \geq -\kappa \alpha T+\kappa \sum_{j\in A_T} a_j \frac{m_j}{\pi_j}
    \]
    \[
    \sum_{j\in A_T} a_j \frac{m_j}{\pi_j} \leq \alpha T+\frac{q_{T+1}-q_1}{\kappa}
    \]
    First, take any $j \leq T-D-1$,
    \[
    j+1+d_j\leq T-D-1+1+d_j \leq T.
    \]
    Therefore, $\{1,\cdots, T-D-1\}\subseteq A_T$. Since all summands are nonnegative, the sum over this subset is at most the sum over the entire set.
    \[
    \sum_{j=1}^{T-D-1} \frac{a_j m_j}{\pi_j}\leq \sum_{j\in A_T} \frac{a_j m_j}{\pi_j} \leq \alpha T + \frac{q_{T+1}-q_1}{\kappa}
    \]
    Given $\mathcal{D}_j$, $m_j$ is fixed. 
    \[
    \mathbb{E}\left[m_j-\frac{a_j m_j}{\pi_j} \mid \mathcal{D}_j\right] = 0
    \]
    If $m_j=1$, $1-\frac{a_j}{\pi_j}=\begin{cases}
        1 & \text{if } a_j=0 \\ 1-\frac{1}{\pi_j} & \text{if } a_j =1
    \end{cases}$;
    If $m_j=0$, $m_j-\frac{a_j m_j}{\pi_j} = 0$. 
    Therefore, this quantity takes one of the following values: $\{0,1,1-\frac{1}{\pi_j}\}$. 
    Since $\pi_j \geq \pi_{\min}$, 
    $1-\frac{1}{\pi_j}\geq 1-\frac{1}{\pi_{\min}}$. 
    Thus, $m_j-\frac{a_j m_j}{\pi_j} \in [1-\frac{1}{\pi_{\min}}, 1]$ with length $\frac{1}{\pi_{\min}}$. By Hoeffding's inequality, with probability at least $1-\delta$,
    \[
    \sum_{j=1}^{T-D-1} \left(m_j-\frac{a_j m_j }{\pi_j}\right) \leq \frac{1}{\pi_{\min}}\sqrt{\frac{T\ln(1/\delta)}{2}}
    \]
    Then, for $j=T-D,\cdots, T$, there are $D+1$ wafers, each satisfying $m_j\leq 1$. $\sum_{j=T-D}^T m_j \leq D+1$.
    \begin{align*}
        \sum_{n=1}^T m_n & = \sum_{j=1}^{T-D-1} \frac{a_j m_j}{\pi_j} + \sum_{j=1}^{T-D-1} \left(m_j - \frac{a_j m_j }{\pi_j }\right) + \sum_{j=T-D}^T m_j \\
        & \leq \alpha T + \frac{q_{T+1}-q_1}{\kappa} + \frac{1}{\pi_{\min}}\sqrt{\frac{T\ln(1/\delta)}{2}}+D+1 \\
        \frac{1}{T}\sum_{n=1}^T m_n & \leq \alpha + \frac{q_{T+1}-q_1}{\kappa T} + \frac{D+1}{T} + \frac{1}{\pi_{\min}}\sqrt{\frac{\ln(1/\delta)}{2T}}
    \end{align*}
    Taking expectations, the second term has mean zero, and $q_{T+1}-q_1 \leq q_{\max}-q_{\min}$.
    \[
    \mathbb{E}\left[\frac{1}{T}\sum_{n=1}^T m_n\right] \leq \alpha + \frac{q_{\max}-q_{\min}}{\kappa T} + \frac{D+1}{T}
    \]
\end{proof}

\end{document}